\RequirePackage[T1]{fontenc}
\documentclass[10pt,conference]{IEEEtran}
\IEEEoverridecommandlockouts
\usepackage{cite}
\usepackage{amsmath,amssymb,amsfonts}
\usepackage{graphicx}
\usepackage{textcomp}
\usepackage{newunicodechar}
\usepackage{xcolor}
\usepackage[hyphens]{url}
\usepackage{booktabs}
\usepackage{placeins}
\usepackage[hidelinks]{hyperref}
\newunicodechar{—}{---}
\newunicodechar{–}{--}
\newcommand{\CC}{C/C++}
\providecommand{\Description}[1]{}
\hypersetup{
  pdftitle={FACET: Leveraging Bidirectional Program Slicing and LLMs for Vulnerability Detection},
  pdfauthor={Het Riteshkumar Shah; Dhruv Sharma; Arun Balaji Buduru; Pankaj Jalote}
}

\begin{document}

\title{FACET: Leveraging Bidirectional Program Slicing and LLMs for Vulnerability Detection}
\author{
  \IEEEauthorblockN{Het Riteshkumar Shah\textsuperscript{*}\thanks{\textsuperscript{*}Equal contribution.},
    Dhruv Sharma\textsuperscript{*}, Arun Balaji Buduru, and Pankaj Jalote}
  \IEEEauthorblockA{Indraprastha Institute of Information Technology Delhi, New Delhi, Delhi, India\\
    \{het22213, dhruv22170, arunb, jalote\}@iiitd.ac.in}
}

\maketitle

\begin{abstract}
Vulnerability detection in C/C++ code is difficult because vulnerabilities often arise from data-flow and control-flow relationships spanning multiple locations rather than individual statements. While LLMs show promise due to their ability to capture higher-level semantics, existing LLM-based approaches operate on raw function text, forcing models to implicitly infer vulnerability-relevant dependency chains within large, noisy contexts—a limitation that is especially acute on benchmarks like PrimeVul, where vulnerable and patched functions differ by only a few lines. We propose FACET (Forward-And-backward Code Embedding Transformer), a framework that explicitly models dependencies via bidirectional program slicing: backward slices capture the origins and preconditions of program state, while forward slices capture downstream effects and propagation. A fine-tuned LLM encodes both slice types, and cross-attention fuses their representations before CWE classification. We hypothesized that explicit bidirectional dependency modeling would outperform raw-text fine-tuning and retrieval-augmented baselines. We evaluate FACET on PrimeVul across five open-source LLM backbones and find that it consistently outperforms the compared methods, suggesting that the benefits of its slicing-based architecture are not specific to a particular backbone. These results demonstrate that explicit bidirectional program slicing offers a more robust strategy for vulnerability detection than relying on raw code or external retrieval context alone.
\end{abstract}

 
\section{Introduction}
\label{sec:intro}
Software vulnerabilities remain one of the most consequential failure modes in modern systems, where a single memory-safety flaw in a widely deployed \CC{} codebase can expose millions of users to exploitation or system compromise. As codebases grow in size and complexity, manual code review---the traditional safeguard---becomes impractical at scale, making automated vulnerability detection (VD) an engineering necessity rather than a research curiosity~\cite{ghaffarian2018survey}. While Static Application Security Testing (SAST) tools analyze source code without execution to spot syntactic patterns like unchecked buffer accesses, they rely on hardcoded rules and lack code \textit{semantics}---struggling to verify pointer initialization or buffer bounds, which leads to high false-positive rates and missed subtle flaws~\cite{chakraborty2022deep}.
 
Pre-trained and instruction-tuned Large Language Models (LLMs) such as CodeBERT~\cite{feng2020codebert} and UniXcoder~\cite{guo2022unixcoder} offer stronger code comprehension than classical SAST across both fine-tuned and zero-/few-shot settings~\cite{sheng2026llmsecurity,zhou2025vdrepair,lin2025mammoth}, yet standard pipelines process raw functions as \emph{flat token sequences}. Passing an entire function forces the model to distribute its attention across every token, obscuring subtle, multi-statement \CC{} flaws---such as a missing check or wrong sequence---within surrounding benign code. Scaling model parameters or broadening pre-training alone does not resolve this \emph{representation dilution} problem, as the input still lacks focused, dependency-aware views. This limitation is particularly acute on benchmarks like PrimeVul~\cite{ding2025primevul}, which applies strict de-duplication, chronological splitting, and pairs vulnerable functions with patched counterparts differing by only a few lines---exposing models that rely on surface-level pattern matching rather than true security reasoning~\cite{chakraborty2022deep}.

Vulnerability detection requires isolating which specific dependency chain is broken rather than understanding every part of the program equally. Program slicing~\cite{yamaguchi2014cpg} provides this by extracting only the statements connected to a point of interest through data or control dependencies: a \emph{backward} slice traces upstream origins and preconditions (e.g., pointer initialization), whereas a \emph{forward} slice tracks downstream propagation (e.g., use-after-free paths). Together, these two directions capture complementary structural views, giving the LLM the focused context needed to accurately detect vulnerabilities.
 
Building on this idea, we propose \textbf{FACET} (\textbf{F}or\-ward-\textbf{A}nd-back\-ward \textbf{C}ode \textbf{E}m\-bed\-ding \textbf{T}rans\-former), a framework designed to leverage these directional views. FACET decomposes each \CC{} function into a fixed budget of forward and backward program slices using the Joern static analysis tool~\cite{yamaguchi2014cpg}, independently embeds each slice with a fine-tuned LLM, and fuses the resulting representations through cross-slice attention~\cite{vaswani2017attention} and mean pooling before producing a multi-class CWE prediction. Evaluated systematically by plugging five open-source LLMs into our framework in the primary five-CWE PrimeVul setting, FACET achieves a peak Macro-F1 of 48.20\%---outperforming standard raw-text fine-tuning by 28.49 percentage points on average across backbones and the leading retrieval-augmented baseline by 14.75 percentage points~\cite{wu2026mulvul}, with gains extending to the full 130-CWE benchmark.
 
\textbf{Contributions.} In this paper, we: (1) propose \textbf{FACET}, a novel architecture that decomposes \CC{} functions into bidirectional program slices, encodes each slice individually via LLM fine-tuning, and applies cross-attention to obtain a rich contextual embedding for vulnerability detection; (2) demonstrate on PrimeVul that slice-based fine-tuning consistently outperforms raw-text fine-tuning and competing baselines across both the primary five-CWE setting and the full 130-CWE label set (evaluated with Qwen3-4B); and (3) present an ablation study (Section~\ref{sec:research_questions}) showing that combining both slicing directions outperforms either direction alone and revealing CWE-specific directional sensitivities to guide future vulnerability-specific slicing strategies.

\section{Related Work}
\subsection{Deep Learning and LLMs for Vulnerability Detection}
Early neural detectors framed vulnerability detection as sequence classification over program slices, with VulDeePecker~\cite{li2018vuldeepecker} feeding API-centered slices into bidirectional LSTMs and SySeVR~\cite{li2022sysevr} expanding to four syntax- and semantics-based program representations. Subsequent Transformer encoders such as CodeBERT~\cite{feng2020codebert}, UniXcoder~\cite{guo2022unixcoder}, and LineVul~\cite{fu2022linevul} (which adds line-level attention for localization) improved function-level classification, while larger instruction-tuned LLMs have been applied via prompting and static rules in GPTScan~\cite{sun2024gptscan} and specialized prompt routing in iCodeReviewer~\cite{peng2025icodereviewer}.

Complementary work targets interpretability and robustness via instruction-tuned explanations (LLMVulExp~\cite{mao2025llmvulexp}) or counterfactual GNN training (VISION~\cite{egea2025vision}). Unlike methods operating on flat function sequences, FACET independently encodes and fuses bidirectional slices to isolate subtle multi-statement flaws.

\subsection{Graph-Augmented and Slicing-Based Analysis}
To capture program structure, Yamaguchi et al.~\cite{yamaguchi2014cpg} introduced the Code Property Graph (CPG), which Devign~\cite{zhou2019devign} leverages via GNNs for function-level detection, while GraphCodeBERT~\cite{guo2021graphcodebert} integrates data flow into pre-training and SCALE~\cite{wen2024scale} builds LLM-annotated comment trees.

More recently, LLMxCPG~\cite{lekssays2025llmxcpg} fine-tunes LLMs on CPG-guided backward slices, VulReaD~\cite{mukhtar2026vulread} retrieves CPG facts at inference time, and CPRVUL~\cite{li2026cprvul} extends CPG context across repository boundaries. Rather than flattening selected code into a single sequence, FACET independently embeds a fixed budget of forward and backward slices and learns cross-slice fusion.

\subsection{Evaluation Reliability and the Paired-Sample Challenge}
Chakraborty et al.~\cite{chakraborty2022deep} demonstrated that data duplication and commit-based label noise in legacy benchmarks like BigVul~\cite{fan2020bigvul} inflate performance and mask poor generalization, while Lin and Mohaisen~\cite{lin2025mammoth} highlighted language-dependent fragility in zero-/few-shot settings. PrimeVul~\cite{ding2025primevul} addresses these flaws through strict de-duplication, chronological splitting, and paired vulnerable/patched functions differing by only a few lines---causing prior models to drop sharply and directly testing vulnerability-specific reasoning.

Finally, inference-time agentic frameworks such as MulVul~\cite{wu2026mulvul} (multi-agent routing with SCALE retrieval and prompt evolution) and VulTrial~\cite{widyasari2026vultrial} (adversarial mock-court deliberation) enrich context dynamically, complementing FACET's architectural focus on bidirectional slice representation and fine-tuning.

\section{FACET: Forward-And-backward Code Embedding Transformer}
\label{sec:method}

\textbf{Overview.}
FACET is a framework that takes a C/C++ program as input and produces a multi-class CWE prediction. The approach is structured around three main stages: (1) Multi-Slicing: The input function is decomposed into a set of bidirectional (forward and backward) program slices that isolate only the security-critical dependency chains. (2) Slice Embedding: Each extracted slice is encoded individually, combined with LLM fine-tuning, to produce a set of distinct, dependency-focused vector representations. (3) Cross-Attention Fusion and Classification: A cross-attention mechanism is applied over these individual slice representations, allowing them to query each other and share context. An unweighted mean of the updated slice embeddings is passed to the final classification head for vulnerability detection.

We describe each of these components in detail below.

\begin{figure*}[t]
  \centering
  \includegraphics[width=0.9\textwidth]{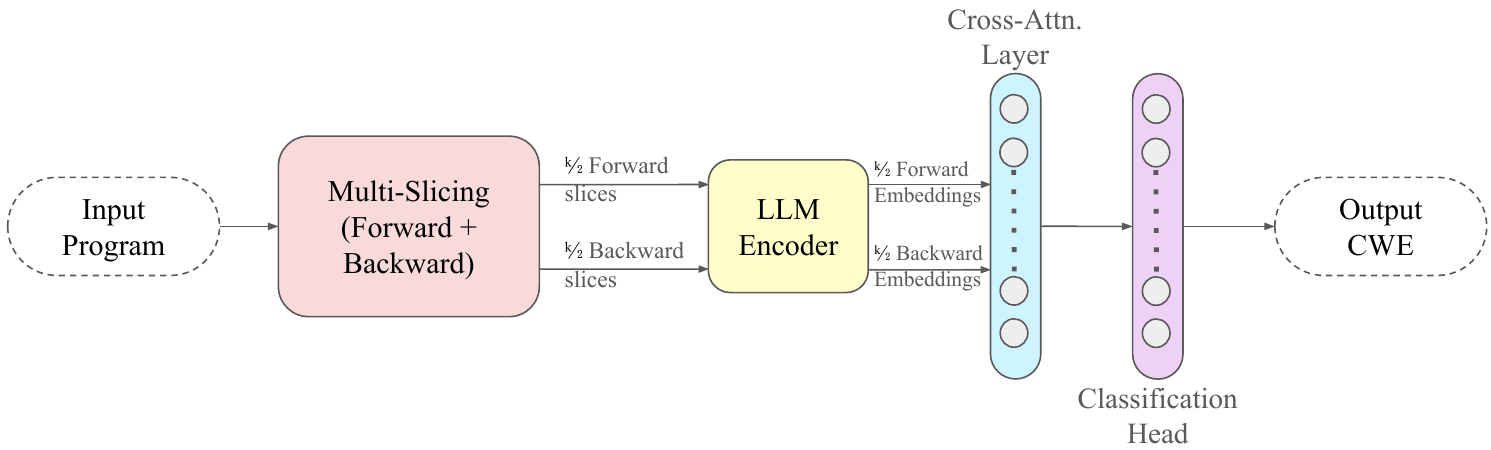}
  \caption{Architecture of FACET: A C/C++ function is decomposed into forward and backward program slices using Joern. Each slice is independently embedded by mean pooling the final-layer token representations of a fine-tuned LLM. Each slice queries the other slice embeddings through cross-attention; the updated representations are mean-pooled before the classification head predicts the CWE type.}
  \Description{An input program passes through forward and backward multi-slicing and an LLM encoder with token-level mean pooling. Each current slice supplies the query, while the other slices supply keys and values for cross-attention. The updated slice embeddings are mean-pooled for CWE classification.}
  \label{fig:architecture}
\end{figure*}

\subsection{Multi-Slicing}
\label{sec:multi_slicing}

A \textit{program slice} is a subset of program statements that are connected by data or control dependencies relative to a chosen point in the code, called the \textit{slicing criterion}. A \textit{backward slice} from a criterion collects all statements that may have affected the value at that point---tracing the origins of variables and conditions. A \textit{forward slice} from a criterion collects all statements that may be affected by the value at that point---tracing how a variable propagates through subsequent computations. FACET performs interprocedural forward and backward slicing. Slicing criteria are selected within the target function, but dependency traversal may cross function-call boundaries. Consequently, a slice can include dependency-relevant statements from other functions, while the classification label remains associated with the target function.

FACET uses Joern \cite{yamaguchi2014cpg} to build the Code Property Graph (CPG) of each function, which combines the abstract syntax tree, control flow graph, and data dependence graph into a unified structure. From this graph, both forward and backward slices can be computed for any chosen criterion node.

\textbf{Multi-slice extraction.}
Rather than computing a single slice for the entire function, FACET extracts a \textit{budget} of $k$ slices per function, comprising $k/2$ backward slices and $k/2$ forward slices. Backward slices are extracted by taking the last unprocessed line of the function as the criterion, computing the slice, and repeating with the next unprocessed line until $k/2$ backward slices have been collected. Forward slices are extracted analogously, starting from the first unprocessed line and tracing forward dependencies. Lines covered by previous slices are tracked but remain available as criteria for subsequent slices, allowing dependency chains to overlap. All $k$ slices are directional slices; no additional or replacement residual slice is used.

The slice budget and per-slice token cap control GPU memory consumption and training time. Increasing the number of slices increases memory use and slows training, with larger configurations encountering out-of-memory (OOM) failures. We therefore cap each slice at 1024 tokens and use $k=16$ by default, with eight slices in each direction. This configuration balances dependency coverage against training cost; it does not guarantee that every function line is retained after slice selection and truncation. We select the first $k/2$ slices generated in each direction, leaving vulnerability-specific selection strategies for future work.

\textbf{Illustrative example.}
To illustrate the two slice directions, consider the following simplified C++ program:

\begin{figure*}[t]
  \centering
  \includegraphics[width=0.9\textwidth]{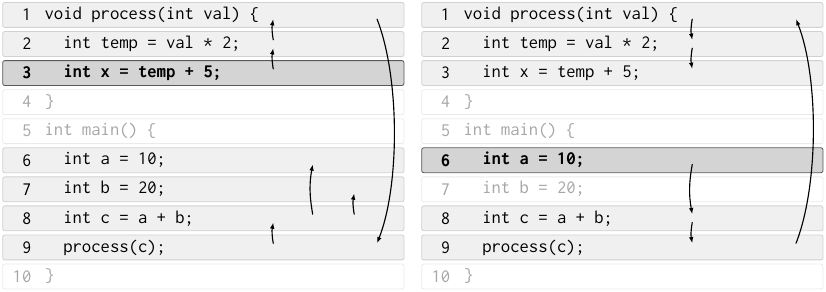}
  \caption{Interprocedural backward and forward slicing of the same C++ program. \emph{Left:} Backward slice from Line 3 (\texttt{int x = temp + 5}). Highlighted lines are those that causally affect the value at this statement: the definition of \texttt{temp} (Line 2), the parameter \texttt{val} (Line 1), and the caller's argument chain (Lines 6, 7, 8, 9). \emph{Right:} Forward slice from Line 6 (\texttt{int a = 10}). Highlighted lines are those causally affected by this definition: \texttt{c} (Line 8), the call to \texttt{process} (Line 9), parameter \texttt{val} (Line 1), \texttt{temp} (Line 2), and \texttt{x} (Line 3). The independent variable \texttt{b} (Line 7) is correctly excluded. Darker rows mark the slicing criteria; the other highlighted rows belong to the corresponding slice.}
  \Description{Two side-by-side views of the same ten-line C++ program. Left: the backward slice from line 3 includes lines 1, 2, 3, 6, 7, 8, and 9, tracing the dependencies leading to x. Right: the forward slice from line 6 includes lines 6, 8, 9, 1, 2, and 3; the independent variable b on line 7 is not highlighted. Darker rows mark line 3 on the left and line 6 on the right. Arrows retain the dependency-traversal directions of the two examples.}
  \label{fig:slicing_examples}
\end{figure*}

Fig.\ \ref{fig:slicing_examples} (left) shows a backward slice from Line 3 (\texttt{int x = temp + 5}): the slice includes Line 2 (\texttt{temp = val * 2}), Line 1 (parameter \texttt{val}), and the caller's argument chain (Lines 6, 7, 8, 9 in \texttt{main}). Fig.\ \ref{fig:slicing_examples} (right) shows a forward slice from Line 6 (\texttt{int a = 10}): the slice traces how \texttt{a} propagates through \texttt{c} (Line 8), into the call to \texttt{process} (Line 9), and through the called function (Lines 1--3). The variable \texttt{b} (Line 7) is not in the forward slice because it does not depend on \texttt{a}. Each slice is a coherent, dependency-connected subset of the function's statements.

\subsection{Slice Embedding}
\label{sec:slice_embedding}

Each program slice---consisting of lines of code connected by dependencies---is converted into a dense, fixed-length vector using an LLM. Concretely, the lines of code in a slice are joined into a single text segment and passed through the model. We mean-pool the final transformer layer's hidden states across the slice's tokens to obtain one embedding vector per slice.

This dense semantic embedding is then utilized for cross-attention fusion and downstream classification. The fine-tuning process directly aligns these representations with the vulnerability detection objective, ensuring the vectors are optimized for differentiating complex CWE categories.

\subsection{Cross-Attention Fusion and Classification}
\label{sec:cross_attention}

Let $\mathbf{E}\in\mathbb{R}^{k\times d}$ stack the $k$ mean-pooled
slice embeddings, and let $\mathbf{e}_i=\mathbf{E}_{i,:}$ denote the
current slice. For each $i$, $\mathbf{E}_{-i}\in\mathbb{R}^{(k-1)\times d}$
contains only the other slice embeddings. FACET applies single-head
cross-attention~\cite{vaswani2017attention}: the current slice supplies
the query, while the other slices supply the keys and values. The current
slice is excluded from its own key/value bank. An output projection and
residual connection produce the updated representation:
\begin{equation}
  \begin{aligned}
    \mathbf{q}_i&=\mathbf{e}_i\mathbf{W}_Q,\\
    \mathbf{K}_{-i}&=\mathbf{E}_{-i}\mathbf{W}_K,\quad
    \mathbf{V}_{-i}=\mathbf{E}_{-i}\mathbf{W}_V,\\
    \boldsymbol{\alpha}_i&=\operatorname{softmax}
      \left(\frac{\mathbf{q}_i\mathbf{K}_{-i}^{\top}}{\sqrt{d_a}}\right),\\
    \mathbf{H}_{i,:}&=\mathbf{e}_i+
      \boldsymbol{\alpha}_i\mathbf{V}_{-i}\mathbf{W}_O.
  \end{aligned}
  \label{eq:slice_attention}
\end{equation}
Here, $\mathbf{W}_Q,\mathbf{W}_K\in\mathbb{R}^{d\times d_a}$,
$\mathbf{W}_V\in\mathbb{R}^{d\times d_v}$, and
$\mathbf{W}_O\in\mathbb{R}^{d_v\times d}$ are learned projections;
$d_a$ and $d_v$ denote the query/key and value widths. The softmax
normalizes over the $k-1$ other slices. Stacking the updated rows gives
$\mathbf{H}\in\mathbb{R}^{k\times d}$.

The updated slice embeddings are fused by unweighted mean pooling:
\begin{equation}
  \mathbf{z}=\frac{1}{k}\sum_{i=1}^{k}\mathbf{H}_{i,:}^{\top}
  \in\mathbb{R}^{d}.
  \label{eq:mean_fusion}
\end{equation}
A linear head predicts the task label:
\begin{equation}
  \mathbf{p}
    =\operatorname{softmax}
      \bigl(\mathbf{W}_{\mathrm{cls}}\mathbf{z}
      +\mathbf{b}_{\mathrm{cls}}\bigr)\in\mathbb{R}^{C},
  \qquad
  \widehat{y}=\operatorname*{arg\,max}_{1\leq c\leq C}p_c.
  \label{eq:facet_classifier}
\end{equation}
Here, $\mathbf{W}_{\mathrm{cls}}\in\mathbb{R}^{C\times d}$,
$\mathbf{b}_{\mathrm{cls}}\in\mathbb{R}^{C}$, and $C$ is the number of
output classes. The fused vector $\mathbf{z}$ also supplies the contrastive
objective in Section~\ref{sec:fine_tuning}.

\subsection{Fine-Tuning}
\label{sec:fine_tuning}

All components of FACET---the LLM backbone, the cross-attention module and the classification head---are trained jointly on the PrimeVul training set.

\textbf{Input and output.} The model takes as input a \CC{} function and its associated $k$ program slices. Each slice is tokenized and passed through the LLM to obtain its embedding; the classifier uses the fused slice vector in Eq.~\ref{eq:mean_fusion}, not a separate full-function embedding. In the primary five-CWE setting, the model outputs a probability distribution over five CWE classes: CWE-787, CWE-416, CWE-125, CWE-119, and CWE-476.

\textbf{Training objective.} The model is trained with two losses. The primary loss is a standard cross-entropy classification loss over the predicted CWE class distribution. In addition, a Supervised Contrastive Loss \cite{khosla2020supcon} ($\mathcal{L}_{\text{SupCon}}$) is applied to the combined slice vector $\mathbf{z}$.

The contrastive loss is motivated by PrimeVul's paired-sample structure and the fundamental difficulty it poses. A \emph{patched function} is the clean, corrected version of a vulnerable function---the same function body after the security fix has been applied, and therefore free of the vulnerability. Crucially, a vulnerable function and its patched counterpart differ by \emph{only one or a few lines}, while the vast majority of surrounding code is identical. This near-indistinguishability means that without an explicit training signal, the model trivially learns to assign similar representations to both versions: the dominant shared code overwhelms the small vulnerability-specific signal. The contrastive loss directly addresses this by pulling together embeddings of functions that share the same CWE label while pushing the embedding of each vulnerable function away from its patched counterpart in the representation space. By training explicitly on these near-identical pairs, the model is forced to amplify the subtle, semantically critical differences---the few lines that introduce or fix the vulnerability---rather than collapsing representations onto the shared context. The two losses are combined with equal weighting:
\begin{equation}
  \mathcal{L} = \mathcal{L}_{\text{CE}} + \mathcal{L}_{\text{SupCon}}.
  \label{eq:loss}
\end{equation}

\FloatBarrier
\section{Experimental Design}
\label{sec:experiments}

\subsection{Research Questions}
\label{sec:research_questions}

We investigate three concrete research questions:
\begin{itemize}
  \item \textbf{RQ1:} Does providing LLMs with program slices (structured
  dependency views) improve vulnerability detection compared to fine-tuning
  on raw source code?

  \item \textbf{RQ2:} Does bidirectional slicing (fusing forward and backward
  dependency views) improve vulnerability detection over using a single
  slicing direction, and is this benefit uniform across CWE types?

  \item \textbf{RQ3:} Are CWE misclassifications concentrated among a small
  subset of semantically adjacent CWE categories, or distributed broadly
  across all alternative labels?
\end{itemize}

\subsection{Dataset}
\label{sec:dataset}
We use PrimeVul's paired data~\cite{ding2025primevul}. Of PrimeVul's 130 CWE labels, our primary evaluation uses the five most frequent memory-safety CWEs, all of which appear in the MITRE Top~25~\cite{mitre2025cwetop25}: CWE-787, CWE-416, CWE-125, CWE-476, and CWE-119 (Table~\ref{tab:cwe_details}). Restricting the label space gives enough per-class support for the per-CWE directional analysis in RQ2 and keeps the classes concrete; catch-all labels such as CWE-20 (Improper Input Validation) are excluded, and Section~\ref{sec:full_primevul_comparison} reports results on all 130 CWEs. The five CWEs contain 1{,}994 vulnerable functions from 388 projects, each paired with its patched version. The chronological split is strongly imbalanced---CWE-119 has 522 training functions but only 14 in each of validation and test---which motivates Macro-F1 as the primary metric.

The full-PrimeVul evaluation includes non-vulnerable functions as well as
vulnerable functions spanning all 130 CWE types; it is not restricted to
known-vulnerable inputs.

\begin{table}[t]
  \centering
  \setlength{\tabcolsep}{4pt}
  \caption{Dataset Split Used For The Five Selected CWEs}
  \label{tab:cwe_details}
  \begin{tabular}{@{}llrrrr@{}}
    \toprule
    & & \multicolumn{4}{c}{\textbf{Vulnerable functions}} \\
    \cmidrule(l){3-6}
    \textbf{CWE} & \textbf{Name} & \textbf{Train} & \textbf{Valid} & \textbf{Test} & \textbf{Total} \\
    \midrule
    CWE-787 & Out-of-bounds Write      & 258 & 80 & 72 & 410 \\
    CWE-416 & Use After Free           & 177 & 25 & 29 & 231 \\
    CWE-125 & Out-of-bounds Read       & 394 & 61 & 47 & 502 \\
    CWE-476 & NULL Pointer Dereference & 218 & 44 & 39 & 301 \\
    CWE-119 & Buffer Overflow          & 522 & 14 & 14 & 550 \\
    \midrule
    \multicolumn{2}{@{}l}{\textbf{Total}} & \textbf{1{,}569} & \textbf{224} & \textbf{201} & \textbf{1{,}994} \\
    \bottomrule
  \end{tabular}
\end{table}

\subsection{Baselines}
\label{sec:baselines}

We compare FACET against four baselines, all evaluated on the same test set. \textbf{Zero-Shot (No PDG)} prompts the LLM to classify raw function text without structural information or fine-tuning. \textbf{Zero-Shot (With PDG)} augments the raw function with a textual representation of its Program Dependency Graph (PDG), while \textbf{Few-Shot (With PDG)} additionally provides a small number of labeled examples; neither setting involves fine-tuning. Finally, \textbf{Plain Fine-Tuning} adapts the LLM on raw function text without slicing, using the same training setup as FACET.

\subsection{Evaluation Metrics}
\label{sec:evaluation_metrics}

We report Accuracy, Macro-F1, Weighted-F1, and macro- and support-weighted precision and recall. In the five-CWE single-label setting, accuracy equals support-weighted recall. Because the dataset is class-imbalanced, Macro-F1 is our primary metric: it computes the unweighted mean of per-class F1 scores, giving equal weight to each CWE type regardless of how frequently it appears in the dataset. Weighted-F1 is reported as a secondary metric that weights each class by its sample count.

\subsection{Implementation Details}
\label{sec:experimental_setup}

We evaluate FACET with five open-source LLM backbones: Qwen3-4B-Instruct-2507~\cite{yang2025qwen3technicalreport}, Phi-4-mini-instruct~\cite{microsoft2025phi4minitechnicalreportcompact}, Mistral-7B-Instruct-v0.2~\cite{jiang2023mistral7b}, Qwen3.5-4B~\cite{qwenteam2026qwen35omnitechnicalreport}, and 
Deepseek-coder-7b-instruct~\cite{deepseekai2024deepseekcoderv2breakingbarrierclosedsource}. The first four are general-purpose instruction-tuned models in the 4--7B parameter range; 
Deepseek-coder-7b-instruct is a code-specialized model included to examine whether domain-specific pre-training on code provides additional benefit. We deliberately use small to medium open-source models for two practical reasons. First, these models are compute-friendly and full parameter fine-tuning is feasible on a single GPU setup. Second, open-source models are easier to deploy in practice, including in security-sensitive settings where inference must run locally without external API calls. Testing larger models is left for future work. All models are trained with full parameter fine-tuning on a single NVIDIA A100 80GB GPU. Table~\ref{tab:hyperparameters} lists the training hyperparameters used for all experiments.

\begin{table}[htbp]
\caption{Hyperparameter Configuration for FACET Fine-Tuning}
\label{tab:hyperparameters}
\centering
\begin{tabular}{lc}
\toprule
\textbf{Hyperparameter} & \textbf{Value} \\
\midrule
Optimizer & AdamW \\
Peak Learning Rate & $2 \times 10^{-5}$ \\
Weight Decay & $0.01$ \\
LR Scheduler & Cosine \\
Warmup Ratio & 10\% \\
Global Batch Size & 64 \\
Per-Device Batch Size & 8 \\
Gradient Accumulation Steps & 8 \\
Max Training Epochs & 5 \\
Gradient Clipping Threshold & 1.0 \\
Slice Truncation Limit & 1024 tokens \\
Number of Slices ($k$) & 16 (8 Forward + 8 Backward) \\
\bottomrule
\end{tabular}
\end{table}

\subsection{Input Formatting and Prompts}
\label{sec:prompts}

For fine-tuning (both Plain Fine-Tuning and FACET) in the primary five-CWE setting, the model input is formatted as a structured instruction prompt with a system message defining the task and label space, and a user turn containing the code. For FACET, each program slice is included as a separate labeled block before the full function. We use a 1024-token truncation limit for slice chunks. The full-function field does not supply an additional embedding to the slice-fusion module in Section~\ref{sec:cross_attention}. Baselines (Zero-Shot / Few-Shot) use the same system message but without fine-tuning; PDG context is serialized as dependency-edge statements when applicable.

\FloatBarrier
\section{Results and Analysis}
\label{sec:results}

\subsection{RQ1: Program Slices versus Raw Code}
\label{sec:rq1}

\textbf{RQ1: Slice-based inputs consistently outperform raw code.}
In the five-CWE setting, FACET achieves 44.95--48.20\% Macro-F1 across
five backbones, compared with 16.94--19.66\% for Plain Fine-Tuning
(Table~\ref{tab:main_results}). Within-backbone gains range from
26.37 to 30.50 percentage points, averaging 28.49 points.
Qwen3-4B performs best at 48.20\%, versus 17.70\% for its raw-code
baseline and 33.45\% for MulVul, a 14.75-point advantage over the
latter. Zero-shot and few-shot configurations remain weak
(0--7.09\%). Gains across both general-purpose and code-specialized
backbones support dependency-focused representations rather than
an advantage specific to one language model.

\begin{table}[t]
\caption{Multi-Class Vulnerability Classification Performance Across Different Settings and LLM Backbones. All values are percentages; P and R denote precision and recall.}
\label{tab:main_results}
\centering
\small
\setlength{\tabcolsep}{3pt}
\resizebox{\columnwidth}{!}{%
\begin{tabular}{@{}lrrrrrrr@{}}
\toprule
& & \multicolumn{3}{c}{\textbf{Macro}} & \multicolumn{3}{c}{\textbf{Weighted}} \\
\cmidrule(lr){3-5}\cmidrule(l){6-8}
\textbf{Model} & \textbf{Acc} & \textbf{P} & \textbf{R} & \textbf{F1} & \textbf{P} & \textbf{R} & \textbf{F1} \\
\midrule
\multicolumn{8}{@{}l}{\textbf{Zero-Shot (No PDG)}} \\
Mistral-7B & 2.00 & 4.00 & 6.00 & 5.00 & 2.00 & 2.00 & 2.00 \\
Qwen3-4B & 3.00 & 7.00 & 5.00 & 5.00 & 5.00 & 3.00 & 4.00 \\
Phi-4-mini & 0.00 & 0.00 & 0.00 & 0.00 & 0.00 & 0.00 & 0.00 \\
Qwen3.5-4B & 0.00 & 0.00 & 0.00 & 0.00 & 0.00 & 0.00 & 0.00 \\
Deepseek-coder-7b-instruct & 2.59 & 3.39 & 2.89 & 3.12 & 3.79 & 2.59 & 3.08 \\
GPT-5.5 & 2.20 & 3.10 & 2.10 & 2.50 & 3.00 & 2.20 & 2.54 \\
Gemini 3.5 Flash & 3.50 & 4.10 & 3.40 & 3.72 & 4.20 & 3.50 & 3.82 \\
\midrule
\multicolumn{8}{@{}l}{\textbf{Zero-Shot (With PDG)}} \\
Mistral-7B & 0.00 & 0.00 & 0.00 & 0.00 & 0.00 & 0.00 & 0.00 \\
Qwen3-4B & 3.00 & 12.00 & 5.00 & 6.00 & 9.00 & 3.00 & 5.00 \\
Phi-4-mini & 1.00 & 19.00 & 1.00 & 1.00 & 29.00 & 1.00 & 3.00 \\
Qwen3.5-4B & 7.00 & 7.00 & 7.00 & 6.00 & 8.00 & 7.00 & 7.00 \\
Deepseek-coder-7b-instruct & 3.67 & 4.47 & 3.97 & 4.21 & 4.87 & 3.67 & 4.19 \\
GPT-5.5 & 5.20 & 5.80 & 5.10 & 5.43 & 5.90 & 5.20 & 5.53 \\
Gemini 3.5 Flash & 4.70 & 5.30 & 4.60 & 4.93 & 5.40 & 4.70 & 5.03 \\
\midrule
\multicolumn{8}{@{}l}{\textbf{Few-Shot (With PDG)}} \\
Mistral-7B & 0.00 & 0.00 & 0.00 & 0.00 & 0.00 & 0.00 & 0.00 \\
Qwen3-4B & 0.00 & 0.00 & 0.00 & 0.00 & 0.00 & 0.00 & 0.00 \\
Phi-4-mini & 0.00 & 0.00 & 0.00 & 0.00 & 0.00 & 0.00 & 0.00 \\
Qwen3.5-4B & 0.00 & 0.00 & 0.00 & 0.00 & 0.00 & 0.00 & 0.00 \\
Deepseek-coder-7b-instruct & 0.00 & 0.00 & 0.00 & 0.00 & 0.00 & 0.00 & 0.00 \\
GPT-5.5 & 6.70 & 7.40 & 6.60 & 6.98 & 7.50 & 6.70 & 7.08 \\
Gemini 3.5 Flash & 6.90 & 7.40 & 6.80 & 7.09 & 7.50 & 6.90 & 7.19 \\
\midrule
\multicolumn{8}{@{}l}{\textbf{Plain Fine-Tuning}} \\
Mistral-7B & 18.52 & 17.00 & 17.05 & 16.99 & 18.05 & 18.52 & 18.26 \\
Qwen3-4B & 19.57 & 17.80 & 17.81 & 17.70 & 18.95 & 19.57 & 19.16 \\
Phi-4-mini & 18.77 & 17.60 & 17.35 & 17.45 & 18.75 & 18.77 & 18.74 \\
Qwen3.5-4B & 19.23 & 16.40 & 17.59 & 16.94 & 17.65 & 19.23 & 18.38 \\
Deepseek-coder-7b-instruct & 19.11 & 19.91 & 19.41 & 19.66 & 20.31 & 19.11 & 19.69 \\
\midrule
\multicolumn{8}{@{}l}{\textbf{Wu et al.}~\cite{wu2026mulvul}} \\
MulVul & 32.80 & 34.80 & 32.20 & 33.45 & 34.10 & 32.80 & 33.44 \\
\midrule
\multicolumn{8}{@{}l}{\textbf{FACET (Ours)}} \\
Mistral-7B & 44.28 & 44.69 & 45.29 & 44.95 & 44.63 & 44.28 & 44.43 \\
Phi-4-mini & 45.27 & 46.04 & 46.64 & 46.31 & 45.62 & 45.27 & 45.42 \\
Qwen3.5-4B & 44.78 & 45.44 & 46.04 & 45.70 & 45.12 & 44.78 & 44.92 \\
Deepseek-coder-7b-instruct & 45.48 & 46.28 & 45.78 & 46.03 & 46.68 & 45.48 & 46.07 \\
\midrule
\multicolumn{8}{@{}l}{\textbf{FACET (Best)}} \\
\textbf{Qwen3-4B} & \textbf{46.27} & \textbf{47.89} & \textbf{48.58} & \textbf{48.20} & \textbf{46.37} & \textbf{46.27} & \textbf{46.29} \\
\bottomrule
\end{tabular}
}
\end{table}

\textbf{Contrastive supervision improves slice-based classification.}
Removing the contrastive loss while retaining bidirectional slicing
and fusion yields 30.21--32.35\% Macro-F1 with cross-entropy alone
(Table~\ref{tab:ablation_results}), 13.52--16.32 points below full FACET.
For Qwen3-4B, cross-entropy-only training achieves 31.88\%, compared
with 48.20\% when the contrastive term is included. With slicing and
fusion unchanged, this ablation measures the contribution of the
contrastive objective rather than a change in code representation.
The gains indicate that contrastive supervision complements the
slice-based representation across all five evaluated backbones.

\label{sec:rq2}
\textbf{RQ2: Bidirectional fusion improves aggregate performance.}
With the encoder, fusion architecture, objective, and slice budget
held fixed, combining directions outperforms the stronger
single-direction configuration on all five backbones by
2.33--4.22 Macro-F1 points (mean 3.60;
Table~\ref{tab:ablation_results}). Neither direction is uniformly
stronger: forward-only wins on three backbones and backward-only
on two. These results are consistent with complementary information
from upstream preconditions and downstream effects, making fusion
preferable overall to selecting one fixed direction.

\begin{table}[t]
\caption{Ablation Study: (1) Single-directional slicing vs.\ bidirectional FACET; (2) removing the contrastive loss while retaining bidirectional slicing and fusion (training FACET with $\mathcal{L}_{\text{CE}}$ only). All values are percentages; P and R denote precision and recall. Model abbreviations follow Table~\ref{tab:main_results}.}
\label{tab:ablation_results}
\centering
\small
\setlength{\tabcolsep}{3pt}
\resizebox{\columnwidth}{!}{%
\begin{tabular}{@{}lrrrrrrr@{}}
\toprule
& & \multicolumn{3}{c}{\textbf{Macro}} & \multicolumn{3}{c}{\textbf{Weighted}} \\
\cmidrule(lr){3-5}\cmidrule(l){6-8}
\textbf{Model} & \textbf{Acc} & \textbf{P} & \textbf{R} & \textbf{F1} & \textbf{P} & \textbf{R} & \textbf{F1} \\
\midrule
\multicolumn{8}{@{}l}{\textbf{Backward Slicing Only}} \\
Mistral-7B & 40.80 & 41.06 & 40.66 & 40.82 & 41.94 & 40.80 & 41.34 \\
Phi-4-mini & 40.30 & 40.55 & 40.15 & 40.31 & 41.44 & 40.30 & 40.84 \\
Qwen3.5-4B & 42.29 & 42.04 & 41.64 & 41.80 & 43.43 & 42.29 & 42.83 \\
Qwen3-4B & 43.78 & 44.82 & 44.42 & 44.59 & 44.93 & 43.78 & 44.32 \\
Deepseek-coder-7b-instruct & 40.51 & 41.25 & 40.79 & 41.02 & 41.73 & 40.51 & 41.11 \\
\midrule
\multicolumn{8}{@{}l}{\textbf{Forward Slicing Only}} \\
Mistral-7B & 39.30 & 39.23 & 39.03 & 39.09 & 40.05 & 39.30 & 39.65 \\
Phi-4-mini & 41.79 & 42.71 & 42.51 & 42.58 & 42.54 & 41.79 & 42.14 \\
Qwen3.5-4B & 42.79 & 43.50 & 43.30 & 43.37 & 43.53 & 42.79 & 43.13 \\
Qwen3-4B & 41.29 & 41.37 & 41.17 & 41.23 & 42.04 & 41.29 & 41.64 \\
Deepseek-coder-7b-instruct & 41.23 & 42.08 & 41.55 & 41.81 & 42.62 & 41.23 & 41.91 \\
\midrule
\multicolumn{8}{@{}l}{\textbf{Cross-Entropy Only (No Contrastive Loss)}} \\
Mistral-7B & 30.89 & 31.51 & 31.36 & 31.43 & 32.22 & 30.89 & 31.54 \\
Phi-4-mini & 29.65 & 30.43 & 30.00 & 30.21 & 30.98 & 29.65 & 30.30 \\
Qwen3.5-4B & 30.79 & 31.47 & 31.08 & 31.27 & 31.94 & 30.79 & 31.35 \\
Qwen3-4B & 31.42 & 31.94 & 31.83 & 31.88 & 32.57 & 31.42 & 31.98 \\
Deepseek-coder-7b-instruct & 31.77 & 32.71 & 32.00 & 32.35 & 33.10 & 31.77 & 32.42 \\
\bottomrule
\end{tabular}
}
\end{table}

\textbf{Fusion benefits vary by vulnerability type.}
For Qwen3-4B, CWE-119 shows a large fusion gain: 55.17\% F1
versus 41.30\% backward-only and 34.15\% forward-only, a 13.87-point
gain over the stronger direction. CWE-125 and CWE-416 achieve
52.75\% and 46.67\% F1 with fusion, respectively. Conversely, CWE-476 drops
to 46.15\%, below both single-direction variants (50.17--50.64\%),
while CWE-787 remains comparatively low across configurations
(37.50--40.28\%). Complementary dependency chains may explain the
gains, whereas redundant views or evidence fragmented across slices
may limit other CWEs. These are interpretations, not measured
causes, and the per-CWE evidence covers only one backbone.

\begin{figure}[htbp]
  \centering
  \includegraphics[width=0.85\linewidth]{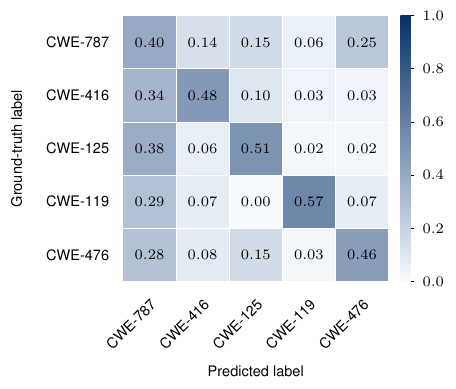}
  \caption{Row-normalized confusion matrix for FACET (Qwen3-4B) on the five-CWE multiclass task}
  \Description{Five-by-five blue heatmap with rows and columns ordered CWE-787, CWE-416, CWE-125, CWE-119, and CWE-476. The displayed diagonal proportions are 0.40, 0.48, 0.51, 0.57, and 0.46. The largest off-diagonal entry is CWE-125 predicted as CWE-787, at 0.38, followed by CWE-416 predicted as CWE-787, at 0.34.}
  \label{fig:confusion_matrix}
\end{figure}

\label{sec:rq3}
\label{sec:confusion_matrix}
\textbf{RQ3: Cross-family errors coexist with asymmetric confusions.}
The Qwen3-4B confusion matrix (Fig.~\ref{fig:confusion_matrix}) gives
per-class recall of 40.28--57.14\% and Macro-Recall of 48.58\%.
Grouping CWE-119/125/787 as buffer-bounds weaknesses and CWE-416/476
as pointer-validity weaknesses, 42 of 108 errors (38.89\%) remain
within families, versus 41.67\% expected if each true class's errors
were distributed uniformly over the other four labels; 61.11\%
cross families. Errors are nevertheless non-uniform: 18 of 47
CWE-125 functions (38.30\%) and 10 of 29 CWE-416 functions (34.48\%)
are predicted as CWE-787. For CWE-125, 19 of 23 errors (82.61\%)
remain within the buffer-bounds family. Thus, errors cross families
overall, yet selected CWEs show substantial within-family
concentration. This descriptive analysis of one backbone and
14--72 test functions per CWE does not identify the causes of these
asymmetric error patterns.

\FloatBarrier
\section{Additional Analyses}
\label{sec:slice_budget}
\begin{figure}[htbp]
  \centering
  \includegraphics[width=0.8\linewidth]{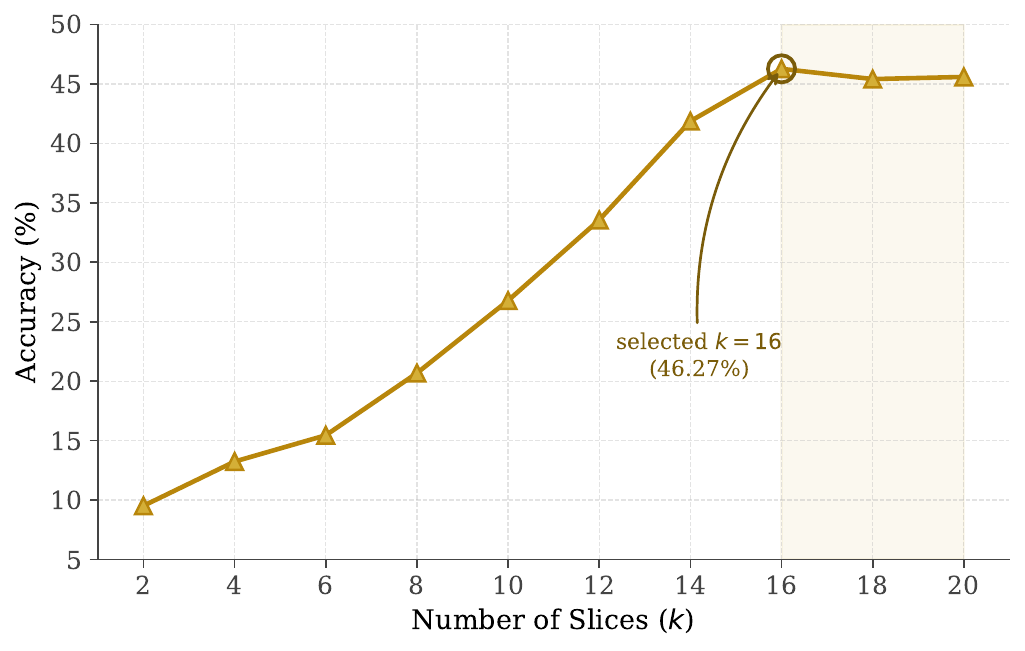}
  \caption{Five-CWE classification accuracy versus the total slice budget $k$ for FACET. The selected budget $k=16$ uses eight slices per direction and reaches the highest plotted accuracy, 46.27\%; larger evaluated budgets do not improve on this value.}
  \Description{Line plot of accuracy in percent against even slice budgets from 2 to 20. Accuracy rises to 46.27 percent at 16 slices, then remains slightly below that peak at 18 and 20 slices.}
  \label{fig:accuracy_vs_slices}
\end{figure}

\noindent\textbf{Sensitivity to the Slice Budget.}\\
Across even slice budgets from 2 to 20 with equal directional allocations,
five-CWE accuracy peaks at 46.27\% with $k=16$ (eight slices per direction);
18 or 20 slices yield no further improvement
(Fig.~\ref{fig:accuracy_vs_slices}). This supports the selected budget and
suggests diminishing returns from additional slices. However, the curve
measures accuracy, not Macro-F1, and neither establishes optimality under
other metrics nor explains the plateau.

\label{sec:full_primevul_comparison}
\noindent\textbf{Comparison on Full PrimeVul.}\\
The full-PrimeVul evaluation includes non-vulnerable functions and
vulnerable functions spanning all 130 CWEs. Using the primary training
protocol, FACET with Qwen3-4B-Instruct-2507 achieves 32.45\% Macro-Precision,
51.35\% Macro-Recall, and 39.77\% Macro-F1
(Table~\ref{tab:full_primevul}). Against published baselines from
Wu et al.~\cite{wu2026mulvul}, it improves on MulVul's 34.79\% Macro-F1
by 4.98 percentage points (14.3\% relative), with precision and recall
gains of 4.55 and 5.16 points. These aggregate gains extend beyond the
five focus CWEs, but evidence from one backbone does not establish
uniform per-CWE improvements or extend the five-CWE directional findings.
Scores across the two label spaces are not directly comparable.

\begin{table}[t]
  \centering
  \caption{Comparison with prior methods on full PrimeVul, including non-vulnerable functions and all 130 CWE types. FACET uses Qwen3-4B-Instruct-2507; all other method results are taken from Wu et al.~\cite{wu2026mulvul}. Method scores are percentages; the final row gives absolute gains over MulVul in percentage points (pp).}
  \label{tab:full_primevul}
  \resizebox{\columnwidth}{!}{%
  \begin{tabular}{@{}lccc@{}}
    \toprule
    \textbf{Method} & \textbf{Macro-Precision} & \textbf{Macro-Recall} & \textbf{Macro-F1} \\
    \midrule
    GPT-4o          & 4.76  & 3.28  & 3.86  \\
    LLM$\times$CPG~\cite{lekssays2025llmxcpg} & 16.80 & 45.80 & 24.58 \\
    LLMVulExp~\cite{mao2025llmvulexp}       & 19.31 & 27.60 & 22.72 \\
    VISION~\cite{egea2025vision}          & 14.91 & 23.12 & 18.12 \\
    MulVul~\cite{wu2026mulvul} & 27.90 & 46.19 & 34.79 \\
    \midrule
    \textbf{FACET (Ours)} & \textbf{32.45} & \textbf{51.35} & \textbf{39.77} \\
    \midrule
    $\Delta$ vs.\ MulVul (pp) & +4.55 & +5.16 & +4.98 \\
    \bottomrule
  \end{tabular}
  }
\end{table}

\label{sec:binary_classification}
\noindent\textbf{Binary Vulnerability Classification.}\\
A single shared bidirectional FACET classifier with
Qwen3-4B-Instruct-2507 predicts \emph{vulnerable} versus
\emph{non-vulnerable} and is evaluated separately on each of the five
CWE-specific subsets (Table~\ref{tab:binary_results}). Macro-F1, averaged
equally over the two binary classes, ranges from 71.18\% for CWE-119
to 76.59\% for CWE-476, a 5.41-point spread. These results assess
vulnerability presence rather than CWE identification and are therefore
not directly comparable with the five- or 130-CWE multiclass scores.

\begin{table}[t]
  \centering
  \caption{Per-CWE binary classification results for a single shared bidirectional FACET classifier with Qwen3-4B-Instruct-2507. Scores are Macro-Precision, Macro-Recall, and Macro-F1 (\%) across the vulnerable and non-vulnerable classes.}
  \label{tab:binary_results}
  \resizebox{\columnwidth}{!}{%
  \begin{tabular}{@{}llrrr@{}}
    \toprule
    & & \multicolumn{3}{c}{\textbf{Macro (\%)}} \\
    \cmidrule(l){3-5}
    \textbf{CWE} & \textbf{Weakness} & \textbf{Precision} & \textbf{Recall} & \textbf{F1} \\
    \midrule
    CWE-787 & Out-of-bounds Write & 73.87 & 79.45 & 76.56 \\
    CWE-416 & Use After Free & 70.69 & 77.68 & 74.02 \\
    CWE-125 & Out-of-bounds Read & 70.21 & 78.54 & 74.14 \\
    CWE-119 & Buffer Overflow & 66.67 & 76.34 & 71.18 \\
    CWE-476 & NULL Pointer Dereference & 74.35 & 78.97 & 76.59 \\
    \bottomrule
  \end{tabular}
  }
\end{table}

\section{Conclusion and Future Work}
We presented FACET, which embeds a fixed budget of forward and backward slices and fuses their representations through cross-slice attention and mean pooling and achieves substantially higher Macro-F1 than plain fine-tuning without slicing across all five tested backbone LLMs, including both general-purpose and code-specialized models. This suggests that structural decomposition of the input---rather than model scale or domain-specific pre-training---is the more important factor for this task. Furthermore, the separate 130-CWE evaluation with Qwen3-4B also outperforms the published MulVul result by 4.98 percentage points in Macro-F1, indicating that the aggregate gains extend beyond the focused five-CWE setting.

The ablation study on slicing direction produced an interesting and practically relevant observation: bidirectional slicing achieves the best aggregate results, but its advantage is not uniform across CWE types. For CWE-476 (NULL Pointer Dereference), using either direction independently outperforms their combination, while CWE-119 (Buffer Overflow) benefits strongly from bidirectional context. This suggests that slicing direction is a relevant variable in vulnerability detection, and that CWE-type-aware slice selection strategies may be worth investigating.

\FloatBarrier
\bibliographystyle{IEEEtran}
\bibliography{references}

\end{document}